\documentclass[conference]{IEEEtran}
\IEEEoverridecommandlockouts
\usepackage{graphicx}
\usepackage{multirow}
\usepackage{tabularx}
\usepackage{array}
\usepackage{amssymb}
\newcolumntype{Y}{>{\centering\arraybackslash}X}
\usepackage{cite}
\usepackage{amsmath,amssymb,amsfonts}
\usepackage{algorithmic}
\usepackage{graphicx}
\usepackage{textcomp}
\usepackage{xcolor}
\def\BibTeX{{\rm B\kern-.05em{\sc i\kern-.025em b}\kern-.08em
    T\kern-.1667em\lower.7ex\hbox{E}\kern-.125emX}}
\usepackage{cleveref}
\usepackage{algorithm}
\usepackage{siunitx}
\newcolumntype{Y}{>{\centering\arraybackslash}X}

\begin{document}
\title{Small RRAM, Large Network: A Small RRAM Crossbar Can Execute Large Neural Networks\\
}
\author{
\IEEEauthorblockN{Wenhao Xing\IEEEauthorrefmark{1},
Xinrui Gong\IEEEauthorrefmark{1},
Eduardo Perez\IEEEauthorrefmark{2},
Sogand Bagheri\IEEEauthorrefmark{2},
Tommaso Rizzi\IEEEauthorrefmark{2},
Tanja Harbaum\IEEEauthorrefmark{3},\\
Christian Wenger\IEEEauthorrefmark{2},
Grace Li Zhang\IEEEauthorrefmark{1}}
\IEEEauthorblockA{\IEEEauthorrefmark{1}Technical University of Darmstadt, Darmstadt, Germany}
\IEEEauthorblockA{\IEEEauthorrefmark{2}IHP -- Leibniz Institute for High Performance Microelectronics, Frankfurt (Oder), Germany}
\IEEEauthorblockA{\IEEEauthorrefmark{3}Karlsruhe Institute of Technology, Karlsruhe, Germany}
\IEEEauthorblockA{\{wenhao.xing, xinrui.gong, grace.zhang\}@tu-darmstadt.de,\\
\{perez, bagheri, rizzi, wenger\}@ihp-microelectronics.com,
harbaum@kit.edu}
}

\maketitle

\begin{abstract}
Mapping a convolutional neural network that exceeds the RRAM crossbar capacity normally requires replacing weights between layers, so repeated program-and-verify operations can dominate inference. We present a reprogramming-free framework that stores one shared basis bank in a single small RRAM crossbar and digitally combines its outputs with layer-specific coefficients to realize all convolutional layers. Because conductance variations in the shared basis vectors affect computations throughout the network, we add a variation-aware regularizer that limits layer sensitivity, as well as calibrated early exits that stop inputs when continued noisy computation is more likely to harm than improve the prediction. 
Measured RRAM characteristics extracted from a $4$ kbit array fabricated in $130\,$nm technology are used to evaluate the proposed solution. 
The results show that the proposed framework consistently restores inference accuracy to at least $96\%$ of the variation-free quantized inference accuracy across all evaluated configurations and variation levels with negligible programming cost. 
\end{abstract}


\section{Introduction}
Deep neural networks (DNNs) are increasingly deployed on resource-constrained edge platforms, where energy efficiency, inference latency, and on-chip storage must be optimized simultaneously. Conventional digital accelerators incur substantial cost because weights and activations are repeatedly transferred between memory and arithmetic units.  
In-memory-computing (IMC) platforms with emerging devices such as Resistive random-access memory (RRAM)~\cite{LifetimeRRAM,AgingAware,StatTraining} and optical devices~\cite{OpticalNN,OplixNet,NearUni} alleviates this issue. Among them, RRAM-based IMC is one of the promising platforms. 
RRAM-based IMC reduces this data movement bottleneck by encoding neural network weights as cell conductances and performing matrix-vector multiplication (MVM) directly in crossbar arrays according to Ohm’s and Kirchhoff’s laws. 
Owing to its high parallelism, non-volatility and high density, RRAM-based IMC is a promising solution for resource-constrained edge inference.\par
Although IMC with RRAM crossbars is promising, practical RRAM deployment faces three major limitations. First, an RRAM cell supports only a limited number of reliably distinguishable conductance states~\cite{b11,b14,b15},
requiring low-bit quantization of weights and activations. 
Second, physical crossbars (e.g., 16$\times$16 or 32$\times$32) are typically much smaller than modern DNNs. When different layers share the same arrays, their weights must be repeatedly reprogrammed during inference. Since multi-level RRAM programming commonly relies on iterative program-and-verify operations, repeated reprogramming introduces considerable latency and energy overhead\cite{b10}.
Third, device-to-device (D2D) variations cause deviations in programmed conductances, introducing weight perturbations that accumulate across layers and degrade inference accuracy\cite{b9,b16,b17,BayesianMemristor,ReliableMemristor,BRoCoM}.


Existing methods address programming efficiency problems. Zhang \textit{et al.}\cite{b7} reduce programming--reading
cycles through predictive programming and fine-tuning, while
Meng \textit{et al.}~\cite{b13} introduce a probabilistic
write-and-verify stopping criterion based on the likelihood of
further error reduction.
Neither eliminates layer-wise weight replacement under limited
crossbar capacity.
BasisN~\cite{b8,BasisSharing} instead combines globally shared bases with
layer-specific coefficients, enabling one-time programming and
cross-layer reuse.
However, in BasisN the size of basis vectors is tied to the crossbar dimension, e.g., \(128\times128\), and the multiplications of multi-bit coefficients and bases require time-multiplexed execution and thus limit concurrent kernel operations.  
More importantly, it does not study how persistent variations in shared bases accumulate across layers and affect inference accuracy, nor how to prevent further accuracy degradation during inference.

To address limited RRAM precision and device variation,
CorrectNet~\cite{b1,CorrectNetPlus} combines Lipschitz regularization with residual
feature-error compensation at locations selected by reinforcement learning and evaluates robustness under multiplicative log-normal weight
variations.
RVComp~\cite{b2} compensates measured programming errors using auxiliary
cells, while RWriC~\cite{b3} sequentially adjusts lower-significance
cell targets to offset accumulated higher-significance errors.
HaLoRA~\cite{b6} corrects RRAM-mapped large language models (LLMs) using accurate SRAM-based
low-rank computations.
Krishnan \textit{et al.}~\cite{b4} add scaled corrections from a
digital SRAM macro to RRAM outputs.
Gu \textit{et al.}~\cite{b5} equalize cell significance through
unary-based non-uniform quantization.
These methods generally assume layer-wise weight mapping and require significant reprogramming costs.

Existing studies
do not jointly answer the central question of this work: how can a small RRAM crossbar execute a large neural network without runtime reprogramming while remaining reliable under conductance variations? 

To answer this question, the challenge is to combine reprogramming-free
execution with variation-resilient inference on a single
small, low-precision crossbar.
In this paper, we address this challenge with a  reprogramming-free and variation-resilient framework. The contributions of this paper are as follows:

\begin{itemize}

\item \textbf{Reprogramming-free inference with Basis Sharing}: We enable reprogramming-free CNN inference using a
single $16\times16$ RRAM crossbar with 2-bit shared basis
values and 8-bit layer-specific digital coefficients.

\item \textbf{Error suppression with Lipschitz regularization}: We formulate a shared-basis Lipschitz regularizer under a state-dependent Gaussian variation model to suppress error amplification across layers.
\item \textbf{Error termination with early exit:} 
We use intermediate classifiers and reliability features to select exits that are likely to improve, rather than harm, the prediction. This limits the exposure to subsequent variation-affected layers and reduces the average computation.
\item We evaluate the framework on VGG16, ResNet18, and ResNet50 across CIFAR-10, CIFAR-100, and Tiny ImageNet. The results show that the proposed framework consistently recovers inference accuracy to at least $96\%$ of the variation-free quantized accuracy across all evaluated configurations and variation levels with negligible programming cost.

\end{itemize}

\section{Background and Motivation}
\subsection{RRAM Basics}
\label{subsec:device_variation} 
\begin{figure}[t]
    \centering
    \includegraphics[width=0.78\columnwidth]{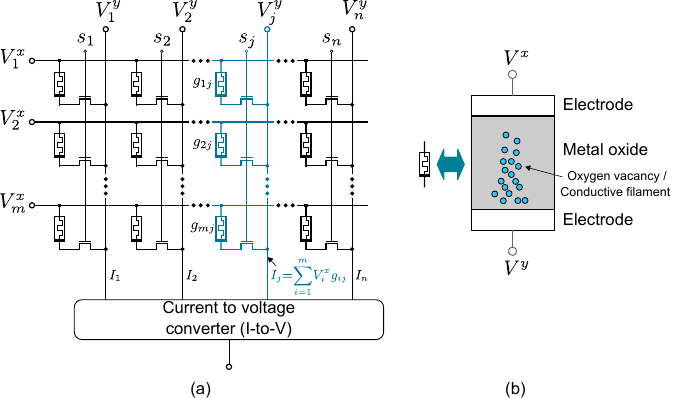}
    \vspace{-2mm}
    \caption{RRAM crossbar computing architecture and device operation principle: (a) matrix-vector multiplication in an RRAM crossbar based on Ohm’s and Kirchhoff’s laws; (b) filamentary switching mechanism of a metal-oxide RRAM cell.} 
    \label{fig:crossbar}
    \vspace{-1.5em}
\end{figure}
RRAM-based IMC performs matrix--vector multiplication (MVM) directly
where neural network weights are stored. As illustrated in
Fig.~\ref{fig:crossbar}(a), a weight is encoded as a cell conductance
$g_{ij}$, while an input is represented by a row voltage $V_i^x$. For an \(m\times n\) crossbar, $m$ and $n$ denotes the number of rows and columns, respectively. Under ideal readout conditions, Ohm's law determines the individual
cell current, and Kirchhoff's current law yields the column output as follows:
\begin{equation}
I_j=\sum_{i=1}^{m}I_{ij}
   =\sum_{i=1}^{m}V_i^x g_{ij}.
\label{eq:crossbar_mvm}
\end{equation}
The resulting currents are sensed and digitized to obtain output
features. By performing multiplication and accumulation within the
array, this architecture exploits computational parallelism and
reduces weight-transfer overhead.

Before inference, the cells must be programmed to the conductances
representing the mapped weights. In filamentary RRAM, programming
pulses modify the conductive filament illustrated in
Fig.~\ref{fig:crossbar}(b), thereby adjusting the cell resistance.
Accurate multi-level programming typically relies on an iterative
program-and-verify procedure: 
each pulse is followed by a read operation, and additional pulses are applied until the target conductance is reached\cite{b12}. These repeated programming and verification steps introduce substantial latency, with finer conductance adjustment requiring more iterations~\cite{b12}.
\subsection{Crossbar Capacity and Reprogramming Overhead} 
\label{subsec:reprogramming}
The on-chip weight capacity is limited by the number and size of available RRAM crossbars. For example, in an extreme case with only
one \(16\times16\) crossbar, modern neural networks cannot be fully mapped onto the array. The same crossbar must therefore be reused by different layers.
In a conventional implementation, the weights of one layer are programmed into the crossbar for computation, after which the array is reprogrammed with the weights of the next layer. Since multi-level
RRAM programming is much slower than reading, repeated reprogramming introduces substantial latency and energy overhead. For example, Eldebiky \textit{et al.}
\cite{b8} report that programming a \(128\times128\) RRAM crossbar can require approximately \(10^{4}\)--\(10^{5}\) programming cycles. Such overhead can significantly reduce the efficiency advantage of
RRAM-based IMC, motivating a reprogramming-free deployment method.

\subsection{Multi-Level Conductance States and Device Variations}
\label{subsec:device_variation}
\begin{figure}[!t]
    \centering
    \includegraphics[width=\columnwidth]
    {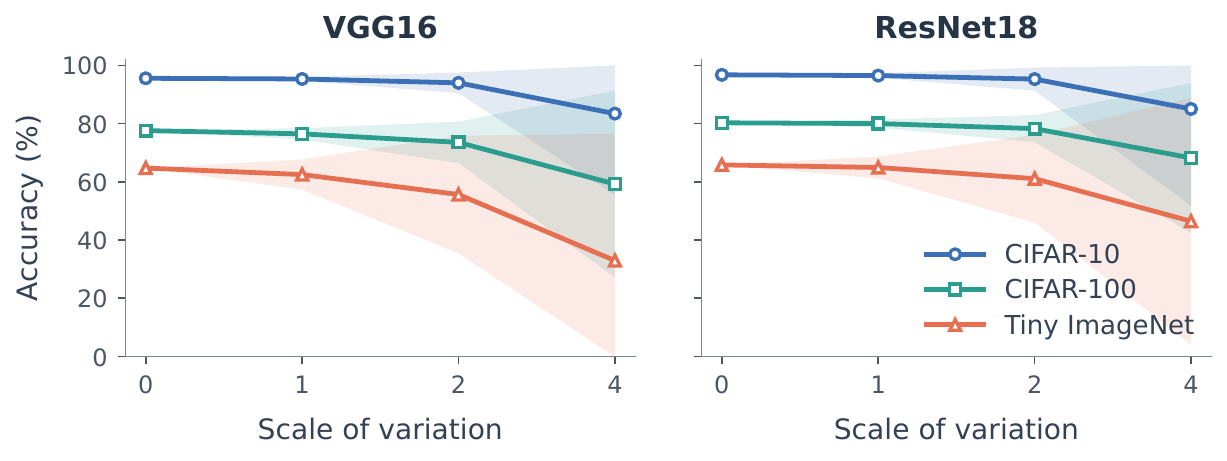}
    \vspace{-2em}
    \caption{Inference accuracy of quantized models under different RRAM variation levels. Markers indicate the mean accuracy, while shaded regions are within $\pm 3$ standard deviations across Monte Carlo simulations. 
    }
\label{fig:variation_impact}
\vspace{-1.5em}
\end{figure}
RRAM technology enables storing multiple bits per cell by encoding the information in discrete conductance levels. In this work, we consider RRAM memory cells with a TiN/Al:HfO2/Ti/TiN material stack fabricated in the back end of line (BEOL) of a $130\,$nm CMOS process line \cite{dorai2024optimization}. Each device is programmed to $4$ different conductance levels corresponding to 2 bits per device. To improve the programming accuracy, the Incremental Step Pulse and Verify Algorithm (ISPVA) \cite{baroni2026drift} is applied to reach the targeted conductance levels. Nevertheless, oxide-based RRAM technology is inevitably affected by variability due to the stochasticity in the reactions for the formation and rupture of the conductive filament in the insulating layer \cite{ielmini2025resistive}. Consequently, the achieved states may deviate from the ideal conductances, causing the encoded weights represented by RRAM cells to differ from their nominal values. Such intrinsic variability is commonly reproduced at the circuit \cite{perez-avila2020behavioral} and system levels \cite{peng2020DNN} by Gaussian distributions. Accordingly, in this work the weight distribution is modeled as follows:

%
\begin{equation}
    \widetilde{W}_{ij}
    =
    W_{ij}+B_{ij},
    \
    B_{ij}\sim\mathcal{N}\!\left(0,\sigma_{ij}^2\right),
    \label{eq:weight_variation}
\end{equation}
where \(\sigma_{ij}\) depends on the target conductance state of the corresponding RRAM cell. The perturbation $B$ on the RRAM crossbar follows a Gaussian distribution according to~\cite{perez2021opt}.
These weight deviations introduce errors into the crossbar outputs and intermediate feature maps, which accumulate and propagate through subsequent network layers.

To demonstrate the impact of device variations on inference accuracy, Fig.~\ref{fig:variation_impact} shows the inference accuracy of quantized networks as the conductance standard deviations are progressively scaled. At the nominal variation level, the models largely retain their original accuracy. As variation increases, however, the mean accuracy decreases while the deviations across RRAM samples grow significantly.
This indicates that variation-induced feature errors propagate and accumulate through deeper layers, motivating the suppression of error propagation for robust RRAM inference.

\section{Methodology}
\label{sec:method}

\begin{figure}[!t]
    \centering
    \includegraphics[width=0.9\columnwidth]{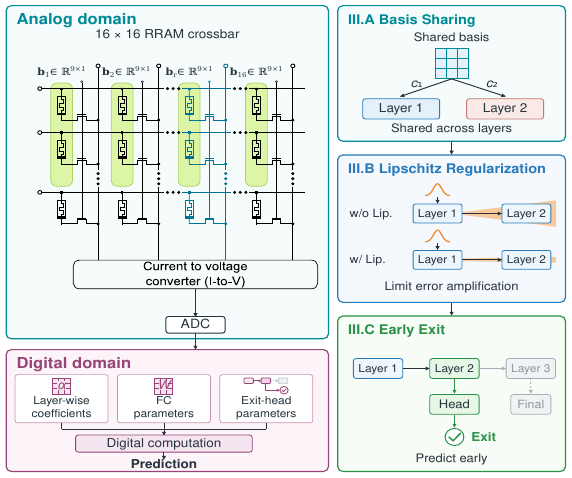}
    \vspace{-1em}
    \caption{Overview of the proposed RRAM-based IMC framework
    integrating basis sharing, Lipschitz regularization, and early exit.}
    \vspace{-1.5em}
    \label{fig:framework}
\end{figure}

Fig.~\ref{fig:framework}
presents the overall framework that enables a small RRAM crossbar to execute DNNs. We first train a CNN in which the filters in all convolutional layers are represented by the linear combinations of the same set of basis vectors and layer-specific coefficients. 
The basis vectors are programmed into the RRAM crossbar only once and remain unchanged throughout the whole inference, while the multiplications with layer-specific coefficients are performed in the digital domain. To improve the robustness against RRAM variations, we 
apply Lipschitz regularization to suppress error propagation across layers. Finally, early-exit classifiers are used to 
allow suitable inputs to exit the network early, so that such inputs avoid computations in deep layers where large variation-induced errors accumulate.

\subsection{Reprogramming-Free CNN Inference on a Single RRAM Crossbar}

\begin{figure}[!t]
    \centering
    \includegraphics{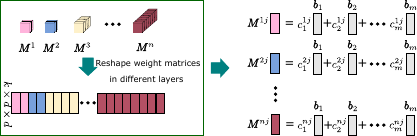}
    \vspace{-1.5mm}
    \caption{Weight matrices are reshaped into vectors, which are represented by linear combinations of shared basis vectors and layer-specific coefficients. } 
    \label{fig:basis}
    \vspace{-1.5em}
\end{figure}

The concept of cross-layer basis sharing is illustrated in Fig.~\ref{fig:basis}, where the weight matrices of the filters $\mathbf{M^1} \dots \mathbf{M^n}$ in different layers are reshaped into $k \times d \times d$ rows with $\mathbf{M}^{ij}$ representing the $j$th partial matrix of $\mathbf{M}^i$ and $d \times d$ denoting the kernel size in a CNN. These partial matrices are then expressed as linear combinations of a set of shared $m$ basis vectors $\mathbf{b_1} \dots \mathbf{b_m}$ and different coefficients $c_1^{ij} \dots c_m^{ij}$.
Instead of storing each partial matrix independently, all partial matrices are constructed
from a shared basis bank $\mathbf{M}^{ij} = \sum_{r=1}^{m} c_{r}^{ij} \mathbf{b}_r$, 
where $c_{r}^{ij}$ is the $r$th coefficient of the $j$th partial  matrix in the $i$th layer. 
In this way, different layers in a CNN reuse the same basis vectors but employ different coefficients to construct their effective weights. The basis vectors and coefficients are jointly optimized during training. We stack the shared basis vectors as columns of a matrix denoted by $\mathbf{W} = [\mathbf{b}_1, \dots, \mathbf{b}_{16}]$.
In Fig. 3 and in our experiments, \(\mathbf{W} \in \mathbb{R}^{9 \times 16}\).

We consider an extreme deployment with a single \(16\times16\) RRAM crossbar and 2-bit cells to validate the proposed methodology. This limits the number of basis vectors to 16. 
Signed 2-bit basis weights are linearly mapped to the four positive conductance states, and the corresponding signed MVM result is recovered after ADC conversion through digital inverse scaling and offset compensation. Activations and the layer-specific digital coefficients are quantized to 8 bits.
Since CNNs such as VGG and ResNet predominantly use \(3\times3\) kernels, each basis vector has a dimension of
\(1\times3\times3=9\).

Taking the first convolutional layer of VGG16 as an example, its
weight tensor is \(\textbf{M}_1\in\mathbb{R}^{64\times3\times3\times3}\), where \(64\) and \(3\) denote the numbers of output and input
channels, respectively, and \(3\times3\) is the kernel size. Therefore, the layer contains \(64\times3=192\) input--output
channel pairs, and each pair requires 16 coefficients to combine the shared basis kernels.


Basis sharing thus avoids the reprogramming cost when a small RRAM crossbar executes a deep neural network.  
Only the shared basis vectors are programmed into the crossbar once, while the linear combinations of basis vectors and coefficients are performed in the digital domain. The shared basis vectors remain unchanged throughout inference, enabling a deep neural network to execute with limited crossbar resources without a time-consuming reprogramming process at runtime.
\subsection{Lipschitz Regularization for Error Suppression}
\label{subsec:d2d_lipschitz}


Conductance variations of RRAM cells cause deviations in the weights of the shared basis vectors and thus introduce errors into the MVM results. These errors are amplified as the affected features propagate through subsequent network layers, degrading inference accuracy significantly. We therefore apply Lipschitz regularization to the function of the shared basis bank
to limit this amplification of input perturbations and improve robustness during inference.
%

A function $f: X \rightarrow Y$ is Lipschitz-constrained 
if it satisfies the following condition under a \(p\)-norm distance metric: 
\begin{equation}
  \left\| f(\mathbf{x_1}) - f(\mathbf{x_2}) \right\|_p \leq k \left\| \mathbf{x_1} - \mathbf{x_2} \right\|_p, \quad \forall \mathbf{x_1}, \mathbf{x_2} \in X
  \label{eq3}
\end{equation}
%
where $\left\|\cdot \right\|_p$ denotes the distance induced by the \(p\)-norm.  For the function $f$, the smallest non-negative constant $k$ satisfying~\eqref{eq3} is called the Lipschitz constant $L(f)=k$ and $f$
is said to be k-Lipschitz.  The Lipschitz constant $L(f)$ describes how $f$
scales with respect to its input. 
If \(L(f)>1\), an input perturbation may be amplified; if \(L(f)\le1\), it is not amplified.\par
\begin{figure}[!t]
    \centering
    \includegraphics[width=\columnwidth]
    {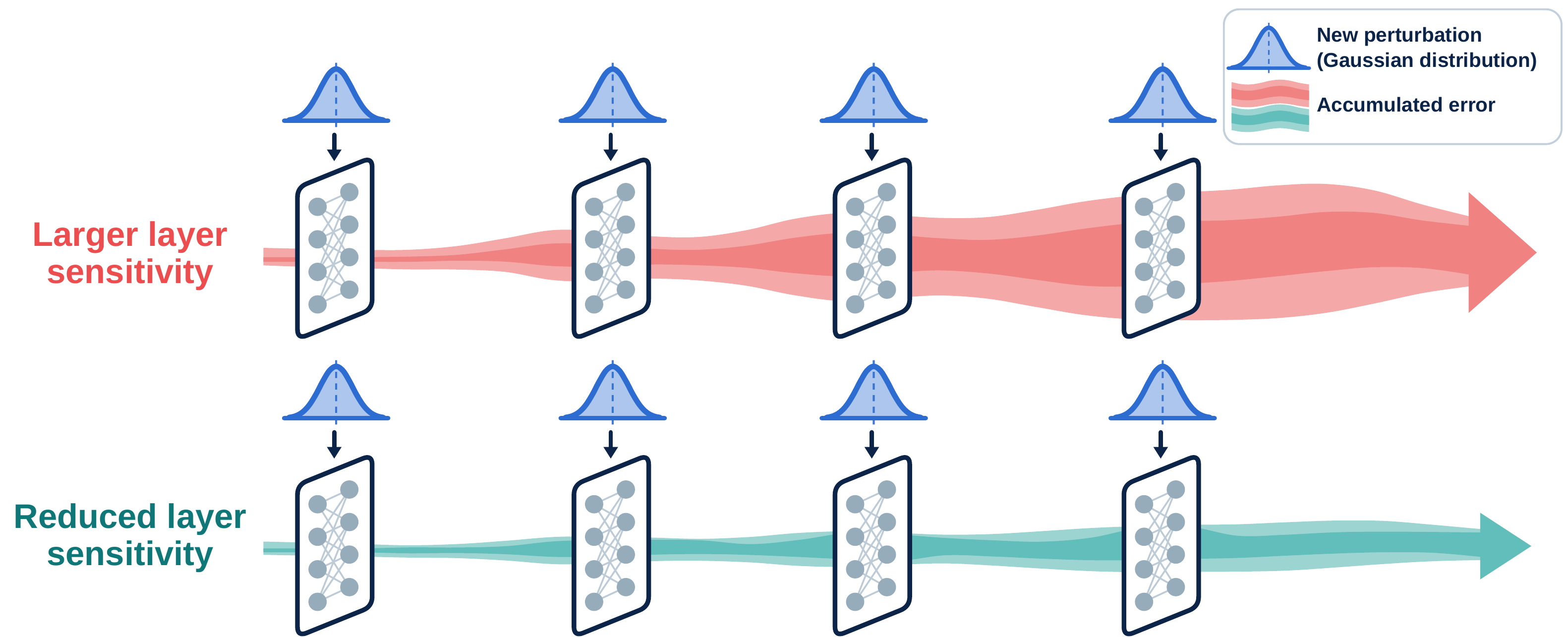}
    \vspace{-2em}
    \caption{Conceptual illustration of Lipschitz regularization suppressing the amplification
    of accumulated perturbations.}
    \label{fig:lipschitz_error_propagation}
    \vspace{-1.5em}
\end{figure}
We apply Lipschitz regularization to the shared basis bank to
suppress the amplification of variation-induced feature errors
across layers, as illustrated in Fig.~\ref{fig:lipschitz_error_propagation}. The MVM operations are performed in the RRAM crossbar, whereas the linear combinations of layer-specific coefficients and basis vectors
are computed in the digital domain. Since conductance variations of RRAM cells 
directly affect the mapped basis vectors, the regularizer targets the shared physical basis bank rather than the complete convolutional layer weights. We use the $\ell_2$ norm to bound error propagation. Under
conductance variation, the function of the shared basis bank
can be expressed as follows:
\begin{equation}
    f_{\mathrm{basis}}(\mathbf{x})
    =
    (\mathbf{W}+\mathbf{B})^{\mathsf T}\mathbf{x},
\end{equation}
where $\mathbf{W}\in\mathbb{R}^{9\times16}$ is the nominal
shared-basis matrix, $\mathbf{B}$ represents its perturbations, and $\mathbf{x}\in\mathbb{R}^{9}$ is the input. 

Let $\mathbf{x}_1$ denote a nominal input patch to the shared
basis bank and let $\mathbf{x}_2$ denote the corresponding input affected by perturbations in preceding layers. Both inputs are evaluated
using the same perturbed shared basis bank. The output
difference due to the input perturbation is therefore measured
by $\|f_{\mathrm{basis}}(\mathbf{x}_1)
-f_{\mathrm{basis}}(\mathbf{x}_2)\|_2$.
Defining $\delta\mathbf{x}=\mathbf{x}_1-\mathbf{x}_2$,
the target Lipschitz condition becomes
\begin{equation}
    \|(\mathbf{W}+\mathbf{B})^{\mathsf T}\delta\mathbf{x}\|_2
    \leq k\|\delta\mathbf{x}\|_2.
\end{equation}

Since directly enforcing the inequality above is challenging, we instead consider  a mean-square design criterion as follows:  

\begin{equation}
\mathbb{E}_{\mathbf B}
\left[
\left\|
(\mathbf{W}+\mathbf{B})^{\mathsf T}\delta\mathbf{x}
\right\|_2^2
\right]
\leq
k^2
\left\|\delta\mathbf{x}\right\|_2^2,
\quad
\forall\,\delta\mathbf{x}.
\label{eq:ms_lip}
\end{equation}
Inequality \eqref{eq:ms_lip} can be simplified as follows: 
\begin{equation}
 \mathbb{E}_{\mathbf B}
 \left[
 (\mathbf{W}+\mathbf{B})
 (\mathbf{W}+\mathbf{B})^{\mathsf T}
 \right]
 \leq
 k^2\mathbf{I}.
 \label{eq:matrix_lip}
 \end{equation}

When expanding the left side of \eqref{eq:matrix_lip}, \(\mathbb{E}[\mathbf{W}\mathbf{B}^{\mathsf T}] = \mathbb{E}[\mathbf{B}\mathbf{W}^{\mathsf T}] = 0\), 
since the cell-level D2D variations $\mathbf{B}$ have a mean value of 0. 
In addition, since variations across different RRAM cells are mutually uncorrelated, \(\mathbb{E}[\mathbf{B}\mathbf{B}^{\mathsf T}]\) reduces to a diagonal matrix whose entries are the accumulated perturbation variances of the corresponding rows, yielding
\begin{equation}
\begin{aligned}
    \mathbf{D}
    &\triangleq
    \mathbb{E}[\mathbf{B}\mathbf{B}^{\mathsf T}]
    = \operatorname{diag}(d_1,\ldots,d_9),
    \
    d_i = \sum_{j=1}^{16}\sigma_{ij}^{2},
\end{aligned}
\label{eq:D_def}
\end{equation}
where $\sigma_{ij}$ denotes the standard deviation of the weight perturbations for the RRAM cell in the $i$th row and $j$th column. 

Substituting \eqref{eq:D_def} into \eqref{eq:matrix_lip} produces
\(\mathbf{W}\mathbf{W}^{\mathsf T}+\mathbf{D}
\leq k^2\mathbf{I}\). Let
\(v_{\max}\) denote the maximum diagonal entry of $\mathbf{D}$.  
Since \(\mathbf{D}\leq v_{\max}\mathbf{I}\), a conservative
sufficient condition
is
\(\mathbf{W}\mathbf{W}^{\mathsf T}
    \leq
    (k^2-v_{\max})\mathbf{I}.
    \label{eq:nominal_budget}\)
%
With \(c=\max(k^2-v_{\max},0)\), to encourage the sufficient condition in \eqref{eq:nominal_budget}, we employ the following regularization objective:
\begin{equation}
    \mathcal{L}_{\mathrm{total}}
    =
    \mathcal{L}_{\mathrm{CE}}
    +
    \beta
    \left\|
        \mathbf{W}\mathbf{W}^{\mathsf T}
        -c\mathbf{I}
    \right\|_2,
    \label{eq:total_loss}
\end{equation}
where \(\mathcal{L}_{\mathrm{CE}}\) is the cross-entropy loss,
\(\beta\) controls the regularization strength, and
\(\|\cdot\|_2\) denotes the matrix spectral norm. In the experiments, we set \(k=1\) and \(\beta=10^{-2}\).

\subsection{Early-Exit for Terminating Error Propagation}
\label{subsec:early_exit}
\begin{figure}[!t]
\centering
\includegraphics[width=0.5\textwidth]{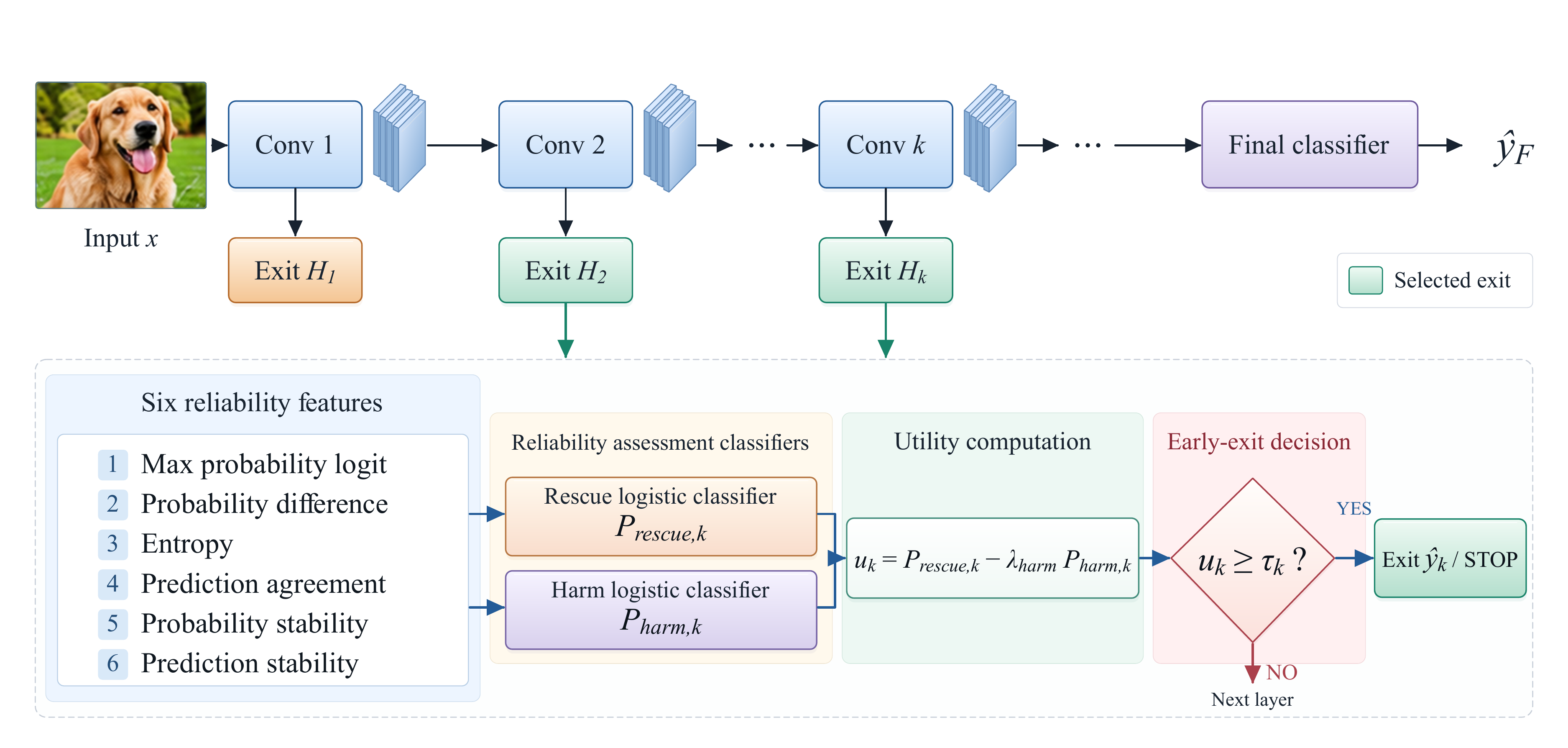}
\vspace{-2em}
\caption{Concept of the early-exit strategy for terminating error propagation.}
\vspace{-1.5em}
\label{fig:double_column}
\end{figure}

\begin{table*}[!t]
\caption{Inference accuracy under different RRAM variation levels.}
\vspace{-1em}
\label{tab:main_results}
\centering
\scriptsize
\setlength{\tabcolsep}{2.0pt}
\renewcommand{\arraystretch}{1.10}

\begin{tabular*}{\textwidth}{@{\extracolsep{\fill}}ll*{14}{c}@{}}
\hline

\multicolumn{2}{c}{}
& \multicolumn{14}{c}{Inference Accuracy (\%)} \\
\cline{3-16}

\multicolumn{2}{c}{}
& \multicolumn{2}{c}{Baseline Acc. }
& \multicolumn{4}{c}{RRAM STD $=1\times$}
& \multicolumn{4}{c}{RRAM STD $=2\times$}
& \multicolumn{4}{c}{RRAM STD $=4\times$} \\
\cline{3-4}
\cline{5-8}
\cline{9-12}
\cline{13-16}

\multicolumn{2}{c}{}
& \multicolumn{2}{c}{}
& \multicolumn{2}{c}{w/o Proposed}
& \multicolumn{2}{c}{w/ Proposed}
& \multicolumn{2}{c}{w/o Proposed}
& \multicolumn{2}{c}{w/ Proposed}
& \multicolumn{2}{c}{w/o Proposed}
& \multicolumn{2}{c}{w/ Proposed} \\
\cline{5-6}\cline{7-8}
\cline{9-10}\cline{11-12}
\cline{13-14}\cline{15-16}

Model & Dataset
& Original & Quant.
& $\mu$ & $\sigma$
& $\mu$ & $\sigma$
& $\mu$ & $\sigma$
& $\mu$ & $\sigma$
& $\mu$ & $\sigma$
& $\mu$ & $\sigma$ \\
\hline

VGG16
& CIFAR-10
& 95.59 & 95.63
& 95.34 & 0.22
& 95.59 & 0.14
& 94.00 & 1.18
& 95.21 & 0.29
& 83.44 & 9.32
& 93.56 & 1.17 \\

& CIFAR-100
& 78.44 & 77.61
& 76.49 & 0.65
& 78.83 & 0.29
& 73.55 & 2.38
& 77.85 & 0.70
& 59.25 & 10.69
& 74.73 & 1.98 \\

& Tiny ImageNet
& 66.85 & 66.06
& 62.50 & 1.73
& 66.58 & 0.27
& 55.65 & 6.73
& 65.38 & 0.57
& 32.95 & 14.51
& 64.30 & 1.20 \\
\hline

ResNet18
& CIFAR-10
& 96.66 & 96.77
& 96.50 & 0.27
& 96.43 & 0.18
& 95.29 & 1.32
& 96.29 & 0.23
& 85.04 & 11.08
& 95.32 & 0.60 \\

& CIFAR-100
& 81.51 & 80.44
& 80.02 & 0.46
& 81.42 & 0.25
& 78.28 & 1.55
& 80.54 & 0.44
& 68.21 & 8.58
& 78.18 & 1.42 \\

& Tiny ImageNet
& 68.92 & 65.80
& 64.94 & 1.25
& 66.90 & 0.22
& 61.09 & 5.02
& 65.90 & 0.52
& 46.47 & 14.12
& 65.24 & 0.68 \\
\hline

ResNet50
& CIFAR-10
& 97.22 & 97.24
& 97.10 & 0.17
& 97.33 & 0.08
& 96.39 & 0.75
& 97.16 & 0.13
& 91.22 & 6.01
& 96.71 & 0.30 \\

& CIFAR-100
& 84.14 & 83.20
& 82.70 & 0.40
& 83.53 & 0.34
& 80.76 & 1.75
& 83.42 & 0.33
& 69.20 & 9.88
& 82.19 & 0.76 \\

& Tiny ImageNet
& 71.40 & 69.77
& 69.15 & 0.52
& 70.84 & 0.20
& 66.69 & 2.37
& 70.25 & 0.37
& 53.20 & 10.98
& 69.59 & 0.57 \\

\hline
\end{tabular*}
\vspace{-1.5em}
\end{table*}


Although Lipschitz regularization suppresses the amplification of
variation-induced feature errors, residual errors can still accumulate
through deep RRAM layers. To reduce unnecessary exposure to such
noisy computation, we introduce an early-exit mechanism that terminates
inference at reliable intermediate predictions, as illustrated in Fig.~\ref{fig:double_column}.

In Fig.~\ref{fig:double_column}, a lightweight classifier head is inserted for each convolutional layer. Each head receives the corresponding feature map
and consists of a \(1\times1\) convolutional layer, a pooling layer, and a fully connected layer for classification. Since these heads are implemented in the digital domain, their parameters do not introduce additional RRAM conductance variations. During inference, if the exit condition is satisfied at a layer, the input exits at that layer. Otherwise the feature map continues through the remaining backbone layers.


However, classifier heads at shallow layers, which capture only low-level patterns, cannot provide reliable classification. Accordingly, we develop a method to select which layers are used in practice to realize early exit. Specifically, we first evaluate whether there is any accuracy degradation after an early-exit classifier head is inserted into each layer individually. We select only those layers where the insertion of an early-exit classifier head does not cause a large accuracy degradation. Afterwards, the selected layers form a subset, from which we select the combination of layers leading to the smallest accuracy degradation. In Fig.~\ref{fig:double_column}, these selected layers correspond to those shown in green.

After the exit locations are determined, we train the classifiers in two stages. 
We first freeze the pre-trained backbone and train only the intermediate classifiers, so that each classifier can learn a useful decision boundary from the features available at its corresponding depth without disturbing the original network. We then jointly fine-tune the intermediate classifiers and the backbone using smaller learning rates. The goal of this fine-tuning is to improve the reliability of early predictions while preserving the accuracy of full-depth inference. 

After training, we determine the exit strategy for inference using independent calibration data. Specifically, 
for a selected exit at the $k$th layer, we first obtain a class probability vector
\(\mathbf{p}_k\) and its predicted class
\(\hat{y_k}=\arg\max p_{k}\). Six scalar features are then extracted from them 
to describe the reliability of the current prediction, as shown in the ``Six reliability features'' block in Fig. 6. These include:
1) Max probability logit: the logit of the maximum class probability;
2) Probability difference: the difference between the largest and second-largest probabilities;
3) Entropy: the output entropy of \(\mathbf{p}_k\);
4) Prediction agreement: the fraction of classifier predictions available up to depth \(k\) that agree with \(\hat{y}_k\);
5) Probability stability: 
 the difference between the probability distributions of two consecutive prediction points;
6) Prediction stability: a binary indicator that
    equals one if the predicted class remains unchanged between the current and preceding selected exits, and zero otherwise.

These six features form a vector
\(\boldsymbol{\phi}_k\in\mathbb{R}^{6}\) for the $k$th layer.
The normalized vector
\(\widetilde{\boldsymbol{\phi}}_k\) is then used to train two
lightweight logistic classifiers for the $k$th layer, corresponding to the ``Rescue logistic classifier'' and ``Harm logistic classifier'' blocks in Fig. 6. Their
outputs, denoted by \(P_{\mathrm{rescue},k}\) and
\(P_{\mathrm{harm},k}\), are computed as follows:
\begin{equation}
\begin{aligned}
    P_{\mathrm{rescue},k}
    &=
    \operatorname{sigmoid}
    \left(
        (\mathbf{w}^{r}_k)^{\mathsf T}
        \widetilde{\boldsymbol{\phi}}_k+b^{r}_k
    \right),\\
    P_{\mathrm{harm},k}
    &=
    \operatorname{sigmoid}
    \left(
        (\mathbf{w}^{h}_k)^{\mathsf T}
        \widetilde{\boldsymbol{\phi}}_k+b^{h}_k
    \right),
\end{aligned}
\label{eq:rescue_harm_probability}
\end{equation}
where \(\mathbf{w}^{r}_k,\mathbf{w}^{h}_k\) and
\(b^{r}_k,b^{h}_k\) are the weights and biases, respectively. 
\(P_{\mathrm{rescue},k}\) estimates the likelihood
that the prediction \(\hat{y}_k\) at the intermediate $k$th layer is correct while the full-network prediction \(\hat{y}_F\) is wrong. In this case,
exiting early rescues an input that would otherwise be
misclassified. Conversely, \(P_{\mathrm{harm},k}\) estimates
the likelihood that \(\hat{y}_k\) is wrong while
\(\hat{y}_F\) is correct, in which case early exit leads to 
a wrong decision.

Since the two outputs above estimate whether early exit would improve or worsen classification compared to completing the full network, we then use their weighted difference to decide whether the input can exit at the $k$th layer, as shown in the ``Utility computation'' block in Fig. 6:
%
\begin{equation}
    u_k
    =
    P_{\mathrm{rescue},k}
    -
    \lambda_{\mathrm{harm}}P_{\mathrm{harm},k},
    \label{eq:exit_decision}
\end{equation}
%
where the hyperparameter \(\lambda_{\mathrm{harm}}\) controls the
relative penalty assigned to the harmful exits and is set to \(4\) in our implementation. 
During inference, the score \(u_k\) is compared with the threshold \(\tau_k\), as illustrated by the ``Early-exit decision'' block in Fig. 6. If \(u_k\ge\tau_k\), the input exits at the \(k\)th layer. Otherwise, the input enters the subsequent layers for further computation. The exit locations and corresponding thresholds \(\tau_k\) are selected exclusively on an independent calibration set, with \(\tau_k\) tuned separately for each dataset, model, and exit layer, without any access to the test set.

\section{Experimental Results}
\label{sec:experimental_results}

The measured 2-bit RRAM cells exhibit four distinct conductance states,
denoted as HRS, LRS1, LRS2, and LRS3. Their measured mean conductances
are \(16.58\), \(113.82\), \(213.69\), and \(306.58~\mu\mathrm{S}\),
with corresponding standard deviations of \(5.03\), \(14.48\),
\(11.29\), and \(5.75~\mu\mathrm{S}\), respectively~\cite{baroni2025enhancing}. These measured
state-dependent statistics are used to construct the RRAM variation
model in the following experiments.

To evaluate the proposed framework, VGG16, ResNet18, and ResNet50
are tested on CIFAR-10, CIFAR-100, and Tiny ImageNet using a single 16$\times$16 RRAM crossbar. Each RRAM cell can hold only 2-bit weights. The original
floating-point models and the quantized models without device
variations are used as references. The measured conductance standard
deviations are scaled by $1\times$, $2\times$, and $4\times$ to
evaluate different variation levels.
For physical validity, conductance samples below zero are clipped to zero. The 2× and 4× cases are synthetic stress tests.
In Table~\ref{tab:main_results},
$\mu$ and $\sigma$ denote the mean inference accuracy and its
standard deviation across $1000$ Monte Carlo simulations, 
respectively. In each Monte Carlo simulation, a single perturbed basis bank is sampled and kept fixed across all layers and channel groups sharing it, as well as across all inputs in the test set. During both training and testing, conductances are sampled from Gaussian distributions whose means and standard deviations depend on each cell’s target conductance state. The label ``\textit{w/o Proposed}'' refers to direct inference with the noisy
quantized network, whereas ``\textit{w/ Proposed}'' includes Lipschitz
regularization and early exit. 

Table~\ref{tab:main_results} shows that device variations substantially
degrade the accuracy of the quantized networks. At $4\times$
variation, the mean accuracy of VGG16 on Tiny ImageNet decreases
from $66.06\%$ without variation to $32.95\%$. The proposed
framework recovers it to $64.30\%$, corresponding to $97.34\%$ of
the variation-free quantized accuracy, while reducing the
standard deviation from $14.51$ to $1.20$ percentage points.
For VGG16 on CIFAR-100, the mean accuracy improves from $59.25\%$
to $74.73\%$. Similar recovery is observed for ResNet18 and ResNet50
on Tiny ImageNet, where accuracy increases from $46.47\%$ to
$65.24\%$ and from $53.20\%$ to $69.59\%$, respectively.



\begin{figure}[!t]
\centering
\includegraphics[width=\columnwidth]{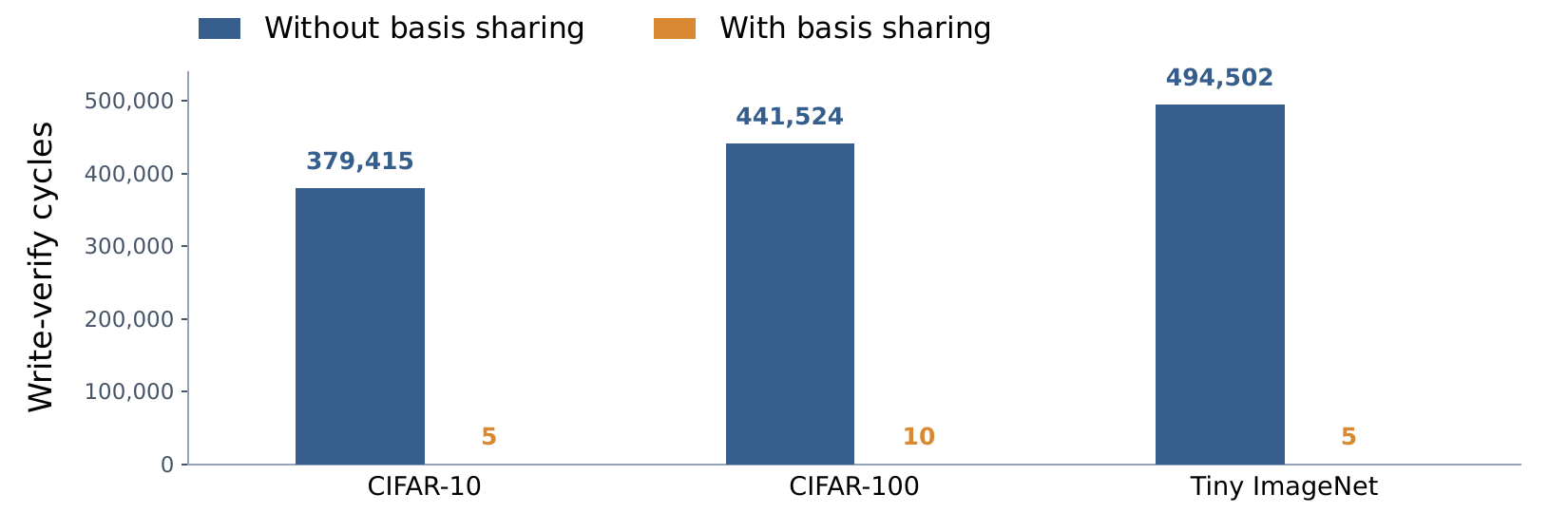}
\vspace{-2em}
\caption{Write--verify cycles for VGG16 with and without basis
sharing on CIFAR-10, CIFAR-100, and Tiny ImageNet.}
\label{fig:cycles}
\vspace{-1.5em}
\end{figure}

Fig.~\ref{fig:cycles} compares the write--verify cycles required
for VGG16 with and without basis sharing. We estimate this programming overhead based on the method mentioned in \cite{b10}.
Without basis sharing, programming requires 379,415, 441,524,
and 494,502 cycles on CIFAR-10, CIFAR-100, and Tiny ImageNet,
respectively.
With basis sharing, these counts decrease to only 5, 10,
and 5 cycles, which are negligible across all three datasets.
This reduction is achieved by programming the shared bases
once and reusing them across layers.


\begin{figure}[!t]
\centering
\includegraphics[width=\columnwidth]{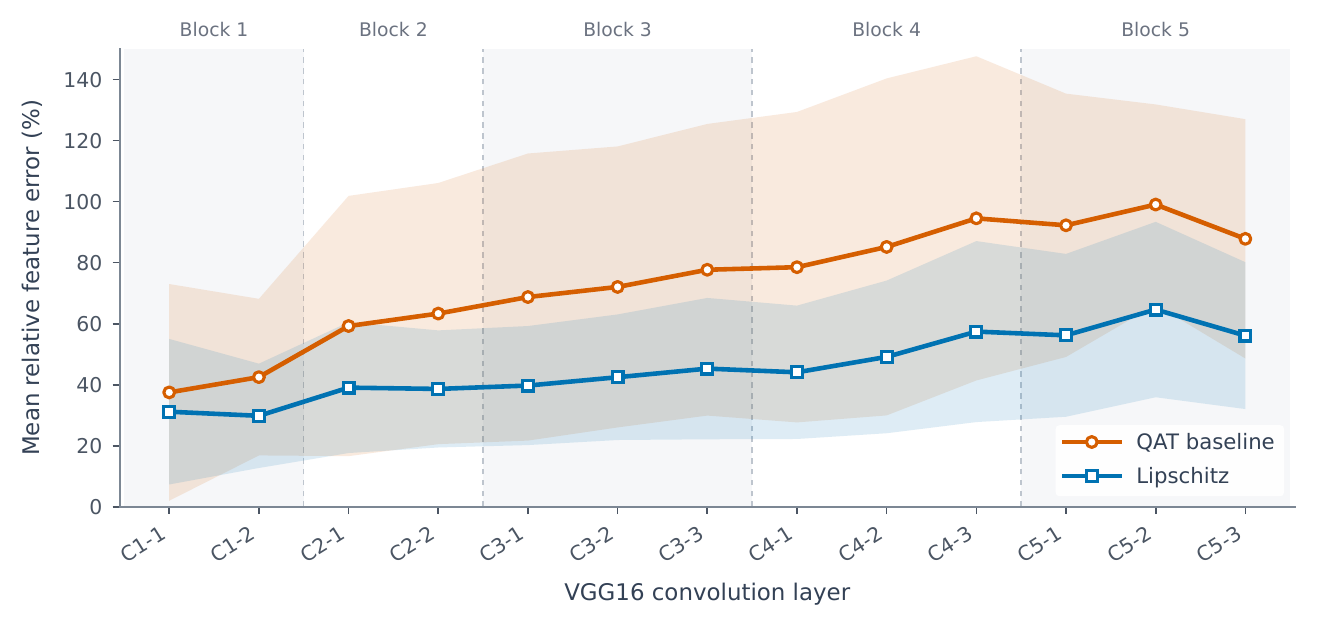}
\vspace{-2em}
\caption{Layer-wise relative feature perturbation of VGG16 on Tiny
ImageNet under $4\times$ RRAM variation.}
\label{fig:feature_error}
\vspace{-2em}
\end{figure}

To evaluate the Lipschitz regularization,
Fig.~\ref{fig:feature_error} compares the layer-wise feature
perturbation of the quantization-aware training (QAT) baseline and the regularized VGG16 on
Tiny ImageNet under $4\times$ variation level. For model $m$, layer $l$,
input $x$, and simulation $t$, the relative perturbation is defined as
\begin{equation}
    \delta_{m,l}^{(t)}(x)
    =
    \frac{
        \left\|
        \widetilde{\mathbf{h}}_{m,l}^{(t)}(x)
        -\mathbf{h}_{m,l}^{\mathrm{nom}}(x)
        \right\|_2
    }{
        \left\|\mathbf{h}_{m,l}^{\mathrm{nom}}(x)\right\|_2
    }.
    \label{eq:relative_feature_perturbation}
\end{equation}
Here, the noisy feature
$\widetilde{\mathbf{h}}_{m,l}^{(t)}(x)$ is compared with the same
model's nominal feature $\mathbf{h}_{m,l}^{\mathrm{nom}}(x)$.
The results are averaged over 100 crossbar simulations and 10,000
inputs, and the shaded regions show the mean plus or minus three 
standard deviations. This figure supports the role of Lipschitz regularization
in limiting error amplification.


%
\begin{table}[!t]
\caption{Ablation results on VGG16 under $4\times$ RRAM variation.}
\vspace{-1em}
\label{tab:ablation}
\centering
\scriptsize
\setlength{\tabcolsep}{2.0pt}
\renewcommand{\arraystretch}{1.12}

\begin{tabular}{@{}lcccccccc@{}}
\hline

\multirow{3}{*}{Method}
& \multirow{3}{*}{Lip}
& \multirow{3}{*}{EE}
& \multicolumn{6}{c}{Inference Accuracy (\%)} \\
\cline{4-9}

& & 
& \multicolumn{2}{c}{CIFAR-10}
& \multicolumn{2}{c}{CIFAR-100}
& \multicolumn{2}{c}{Tiny ImageNet} \\
\cline{4-5}\cline{6-7}\cline{8-9}

& &
& $\mu$ & $\sigma$
& $\mu$ & $\sigma$
& $\mu$ & $\sigma$ \\
\hline

Base
& $\times$ & $\times$
& 83.44 & 9.32
& 59.25 & 10.69
& 32.95 & 14.51 \\

Base+Lip
& $\checkmark$ & $\times$
& 93.47 & 1.23
& 71.84 & 3.08
& 61.84 & 1.72 \\

Base+EE
& $\times$ & $\checkmark$
& 91.98 & 1.90
& 73.34 & 2.49
& 60.90 & 2.57 \\

Base+Lip+EE
& $\checkmark$ & $\checkmark$
& 93.56 & 1.17
& 74.73 & 1.98
& 64.30 & 1.20 \\

\hline
\end{tabular}
\vspace{-2em}
\end{table}

Table~\ref{tab:ablation} evaluates the contributions of
Lipschitz regularization and early exit on VGG16. On CIFAR-100,
the baseline accuracy is $59.25\%$. Lipschitz regularization alone
raises it to $71.84\%$, while early exit alone yields $73.34\%$.
Combining the two techniques reaches $74.73\%$, a gain of $15.48$
percentage points over the baseline. On Tiny ImageNet, the combined method achieves $64.30\%$, exceeding the Lipschitz-only and early-exit-only results by $2.46$ and $3.40$ percentage points, respectively. The combination provides the highest mean
accuracy and the lowest standard deviation on all datasets.

\begin{figure}[!t]
\centering
\includegraphics[width=\columnwidth]{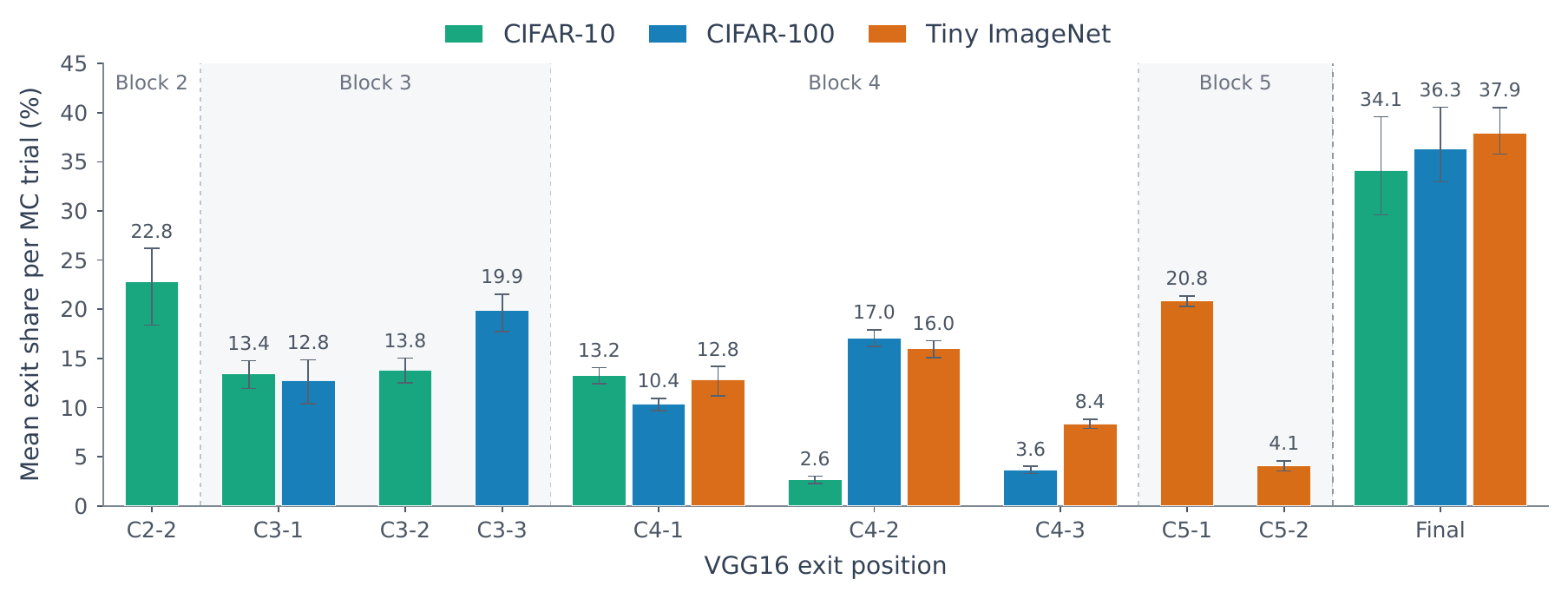}
\vspace{-2em}
\caption{Exit distribution of VGG16 under \(4\times\) RRAM variation, where C\(b\)-\(l\) denotes the \(l\)th convolutional layer in the \(b\)th VGG block.
}
\label{fig:exit_distribution}
\vspace{-1.5em}
\end{figure}

Fig.~\ref{fig:exit_distribution} shows the VGG16 exit
distribution over $1000$ Monte Carlo simulations per dataset. Bars denote mean exit shares and whiskers the 10th--90th percentiles. \textit{Final} denotes the full-depth network.
For CIFAR-10, $22.8\%$ of inputs exit at C2-2, and another
$27.2\%$ terminate at C3-1 or C3-2. Thus, approximately half of the
inputs terminate within the first six convolutional layers.
For CIFAR-100, the largest intermediate exit shares occur at C3-3
($19.9\%$) and C4-2 ($17.0\%$). Tiny ImageNet uses later exits,
with $20.8\%$ of inputs terminating at C5-1. The shares reaching
full depth are $34.1\%$, $36.3\%$, and $37.9\%$ for CIFAR-10,
CIFAR-100, and Tiny ImageNet, respectively. These distributions
reflect both dataset-specific exit placement and input-dependent
termination decisions.



\section{Conclusion}

This paper presents a reprogramming-free and variation-resilient framework for RRAM-based IMC. 
The experimental results demonstrate that basis sharing, Lipschitz regularization, and early exit provide complementary benefits for reliable and efficient RRAM-based edge inference.

\end{document}